\pdfoutput=1
\documentclass[11pt,letterpaper]{article}
\usepackage[margin=1in,top=0.93in,bottom=0.97in,footskip=29pt]{geometry}
\usepackage{lmodern}
\usepackage{amsmath,amssymb,amsthm}
\usepackage{graphicx,booktabs}
\usepackage[font=small,labelfont=bf]{caption}
\usepackage{microtype}
\usepackage{cite,xurl}
\usepackage[hidelinks,bookmarksnumbered=true]{hyperref}
\hypersetup{
  pdftitle={QCeNN-Laya: Routing, Sampling, and Noise in Fixed Householder Circuits for Typed Decisions},
  pdfauthor={Vahid Tavakkoli, Kabeh Mohsenzadegan, Kyandoghere Kyamakya},
  pdfkeywords={Circuit routing, Householder reflections, quantum machine learning, quantum noise, statistical classification.}
}
\newtheorem{proposition}{Proposition}
\begin{document}

\begin{center}
  {\LARGE\bfseries QCeNN-Laya: Routing, Sampling, and Noise\\in Fixed Householder Circuits for Typed Decisions\par}
  \vspace{1.05em}
  {\large Vahid Tavakkoli\textsuperscript{1}\qquad Kabeh Mohsenzadegan\textsuperscript{1}\qquad Kyandoghere Kyamakya\textsuperscript{1,2}\par}
  \vspace{0.6em}
  {\small
    \textsuperscript{1}Institute of Smart Systems Technologies, University of Klagenfurt, Klagenfurt am W\"orthersee, Austria\\[2pt]
    \textsuperscript{2}Facult\'e Polytechnique, Universit\'e de Kinshasa, Kinshasa, Democratic Republic of the Congo\par}
  \vspace{0.5em}
  {\small Corresponding author: Vahid Tavakkoli (email: \href{mailto:Vahid.Tavakkoli@aau.at}{Vahid.Tavakkoli@aau.at}).\par}
\end{center}

\begin{abstract}
A small quantum register can encode many labels, but register width alone reveals little about predictive accuracy or implementation cost. This study evaluates fixed Householder circuits for categorical, ordinal, and binary decisions. A classical procedure fits the reflection vectors, and a deterministic decoder pools all measurement outcomes. The analysis derives exact gate counts and identifies when zero-padding leaves every class probability unchanged. On 2,000 synthetic decisions, noiseless simulation yielded 72.85\% accuracy at seven qubits and 72.75\% at eight. The paired 95\% interval for the difference ranged from $-1.35$ to $1.50$ percentage points. Seven qubits required 50.6\% fewer routed controlled-$Z$ gates on the selected subgraphs. On 3,080 Banking77 examples, expanding the register from seven to eight qubits with 127 hash buckets preserved every ideal prediction, while the dense implementation more than doubled its controlled-X count. Increasing the number of buckets to 255 at eight qubits raised ideal accuracy from 65.29\% to 70.81\%. A ten-qubit refit preserved all predictions at 255 buckets. With 1,023 buckets, ideal accuracy reached 75.62\%, compared with 89.09\% for logistic regression on the same features. On AG News, increasing both width and projection rank raised ideal accuracy by 2.68 points. At 4,096 shots, the sampled difference was $-0.14$ points. Under modeled gate errors, however, all three eight-qubit probes approached the class distribution of a maximally mixed register. These results separate the effects of feature dimension, circuit cost, sampling, and gate noise.

\medskip
\noindent\textbf{Keywords.} Circuit routing, Householder reflections, quantum machine learning, quantum noise, statistical classification.
\end{abstract}

\section{Introduction}
\label{sec:introduction}
A support ticket can raise several distinct questions. Which department should handle it? How urgent is the request? Does the message indicate a risk of cancellation? Each question has a finite set of admissible answers. A classifier can assign probabilities to those answers directly, without generating a response and parsing its text. Typed decision interfaces expose these distinctions through categorical, ordinal and binary outputs \cite{laya0414,typed26}.

The small number of answers makes the register requirement appear modest. Seven qubits, for example, provide 128 basis states for the 77 intents in Banking77. The number of available states says little about the cost of loading a message, the number of gates needed to separate intents or the sampling error in the final prediction. In a circuit with one reflection per class, for instance, the same register can support a four-class or a 77-class task with very different gate counts.

The original QCeNN-Laya preprint \cite{parity} studied parity cells, coherent prefix routing and teacher distillation. Its main multiple-choice experiment used 24 qubits and 300 questions. It also reported preliminary fixed-gate diagnostics. The present study investigates a different implementation in the same project. The fixed Householder circuits use six, seven or eight qubits for Typed Decisions and seven, eight or ten qubits for text classification. The main models learn from benchmark targets. The two studies use different evaluation protocols, so their accuracy figures cannot establish a gain from reducing the register width.

\begin{figure}[htbp]
\centering
\includegraphics[width=\linewidth]{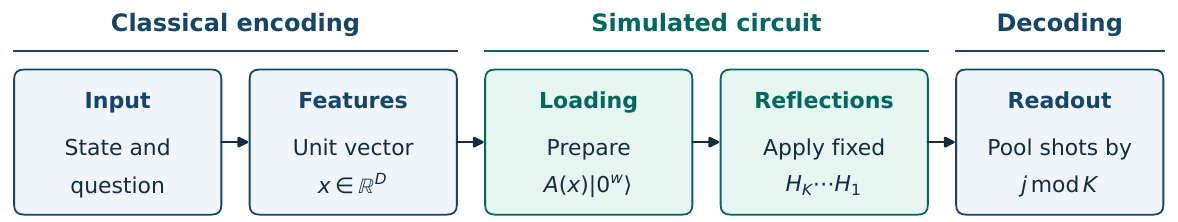}
\caption{Inference for one registered question. Training determines the reflection vectors. For each new input the host computes the loading angles, the simulator applies the circuit, and the decoder pools all measured basis states. Each requested question requires a separate evaluation.}
\label{fig:arch}
\end{figure}

This implementation assigns a separate circuit to each supported question schema or text task. A classical procedure extracts features, fits a set of reflection vectors and compiles the corresponding gates. At inference, only the input preparation depends on the individual example. The circuit then applies the fixed reflections and measures the register. A deterministic decoder assigns every measured bit string to an answer. The model therefore has a precise boundary between classical feature extraction, circuit execution and classical decoding (Fig.~\ref{fig:arch}).

The analysis separates three sources of prediction differences. First, converting a linear classifier into an orthogonal transformation constrains its decision rule. Second, refinement changes the reflection vectors to fit target probabilities. Third, a finite number of measurements can change the most frequent label. Archived predictions at each stage make it possible to measure how many correct decisions the classifier gains or loses at each step.

The experiments cover 20 question schemas in Typed Decisions and two text classification tasks. Each typed question has two, four, or five possible answers. The main comparison pairs each circuit with a ridge classifier trained on the same features. On Banking77, an eight-qubit control preserves the seven-qubit features. This separates the cost of allocating another qubit from the effect of using the extra coordinates to encode text. The accuracy analysis combines new simulations with archived noiseless results \cite{qcenn}. Additional experiments compare linear classifiers on the same hashed features and examine connectivity, gate and readout noise, sampling budgets, and CPU costs. All circuit execution takes place in simulation. The distinction between application performance and device performance matters here. Application benchmarks can track output fidelity as circuit width and depth vary \cite{lubinski23}, while other benchmarks isolate individual hardware or software components \cite{proctor25}. In this study, accuracy measures agreement with task labels. A separate comparison with exact probabilities tests the implementation.

\section{Related work}

\subsection{Quantum classification and classical controls}
Quantum feature maps and circuit classifiers encode observations in quantum states and infer labels from measurement statistics \cite{havlicek19,schuldfeature19,schuld20}. The choice of encoding constrains the functions that a circuit can represent \cite{schuld21}. Hybrid classifiers may also depend on substantial classical preprocessing \cite{benedetti19,mari20}. For classical input data, these dependencies make the choice of baseline especially important \cite{huang21,cerezo22,schuld22}.

Recent classification studies illustrate two choices that affect the interpretation of a benchmark. \'{A}lvarez-Est\'evez compared fixed and trained quantum kernels for two feature maps \cite{alvarez25}. Jha et al. varied the feature map and compared the resulting classifiers with several classical alternatives \cite{jha26}. For each register width in Typed Decisions, both classifiers receive the same features. The comparison within a width therefore holds the representation fixed.

A direct classical implementation of the learned reflections checks whether the circuit realizes the intended probabilities. A second classifier, fitted by ridge regression \cite{ridge70}, tests whether the constrained transformation improves predictive accuracy. The direct evaluator computes the same function as the circuit, whereas ridge regression can make different predictions.

\subsection{Reflection synthesis and discrete decisions}
Householder reflections are a standard tool for orthogonal transformations \cite{householder58}. Quantum circuit synthesis can implement isometries using elementary gates \cite{iten16,shende06}, including decompositions based on Householder reflections \cite{malvetti21}. Uniformly controlled rotations provide a construction for preparing the real states used here \cite{bergholm05,mottonen05}. The present study quantifies the costs of input preparation, class assignment and finite sampling for a dense reflection circuit.

The output interface follows the typed questions exposed by Laya \cite{laya0414,layatyped26}. A registered schema determines both the input fields and the allowable outputs. This restriction differs from general question conditioning and from compositional quantum models of language \cite{lorenz23}. In particular, a new instruction cannot define a new classifier at inference time.

Other approaches learn the text representation itself. Yao et al. pretrained sentence encodings before adapting circuits to downstream tasks \cite{yao25}. Chen et al. used mixed quantum states to model self-attention \cite{chen25}. In the present text classifiers, the host computes a single document vector. The circuit has no access to individual tokens once that vector has been prepared.

\section{Fixed-reflection classifiers}
\label{sec:method}
\subsection{State preparation and measurement}
Let $s$ denote the input and $q$ a registered question with $K$ labels, indexed from zero. For $w$ qubits, let $D=2^w$ and $2\le K\le D$. The host maps $s$ to a unit vector $x=f_q(s)\in\mathbb R^D$. A real amplitude loader prepares $A(x)|0^w\rangle=\sum_{j=0}^{D-1}x_j|j\rangle$. For unit vectors $u_i$ fixed after fitting, define
\begin{equation}
 H_i=I-2u_i u_i^\top,\qquad U=H_K\cdots H_1.
 \label{eq:reflection}
\end{equation}
After applying $U$, the circuit measures all $w$ qubits in the computational basis. A basis index $j$ contributes to label $j\bmod K$, giving
\begin{equation}
 p_y(x)=\sum_{\substack{0\le j<D\\ j\bmod K=y}}(Ux)_j^2 .
 \label{eq:born}
\end{equation}
Every shot contributes once, including when $K$ does not divide $D$. No learned output layer acts on the measured counts.

\subsection{An exact classical evaluator}
\begin{proposition}[Quadratic decision rule]
For each label $y$, let $P_y$ be the diagonal mask with entry $j$ equal to $\mathbf{1}\{j\bmod K=y\}$. The class probabilities satisfy
\begin{equation}
 p_y(x)=x^\top Q_yx,\qquad Q_y=U^\top P_y U .
 \label{eq:quadratic}
\end{equation}
The matrices $Q_y$ are mutually orthogonal projectors that sum to the identity. All $K$ probabilities can be evaluated in $O(KD)$ arithmetic operations with $O(D)$ working memory, excluding the stored vectors and the encoder.
\end{proposition}
\begin{proof}
Each $H_i$ is orthogonal because $u_i$ has unit norm. Conjugation by $U$ preserves the identities $P_y^2=P_y$, $P_yP_{y'}=0$ for $y\ne y'$ and $\sum_yP_y=I$. Equation~\eqref{eq:born} then gives Eq.~\eqref{eq:quadratic}. Starting from $z=x$, each update $z\leftarrow z-2u_i(u_i^\top z)$ costs $O(D)$ operations. One final pass squares and pools the coordinates. The algorithm never constructs a dense projector.
\end{proof}

The quadratic form acts on the encoded vector. A nonlinear feature map can still induce a nonlinear decision boundary in the original input space. At eight qubits, the direct evaluator updates just 256 real coordinates per reflection. This provides a practical reference for the circuit even when the gate sequence is long.

\subsection{Why the reference amplitude matters}
A global change of sign leaves Eq.~\eqref{eq:born} unchanged. To retain information about the sign of a feature vector $h$ with $\|h\|_2=1$, the encoder assigns a separate coordinate the fixed value $b=\sqrt{1-a^2}$, where $0<a<1$. Write $x=(b,ah^\top)^\top$, omitting any fixed zero coordinates. Partitioning $Q_y$ into the reference and feature blocks gives
\begin{equation}
 p_y(x)=b^2q_{00}+2ab\,q_{0h}^{\top}h+a^2h^\top Q_{hh}h .
 \label{eq:cross}
\end{equation}
Replacing $h$ by $-h$ changes the sign of the middle term alone. The difference in class probability is $4ab\,q_{0h}^{\top}h$. The reference can therefore distinguish opposite feature directions whenever this inner product is nonzero. Its presence alone does not guarantee class separation. A different strategy encodes the same data in several qubit blocks \cite{li25}. Here a single fixed coordinate suffices to introduce a term that changes sign under feature reversal.

\subsection{Class occupancy under modulo decoding}
Write $D=mK+r$, with $0\le r<K$. Exactly $r$ labels collect $m+1$ basis states each, while the other $K-r$ collect $m$. Under a uniform distribution over basis states, the total variation (TV) distance between the induced label distribution and the uniform label distribution is
\begin{equation}
 \frac12\left[r\frac{K-r}{DK}+(K-r)\frac{r}{DK}\right]
 =\frac{r(K-r)}{DK}.
\end{equation}
At seven qubits, 51 Banking77 labels receive two basis states each and 26 receive one. At eight qubits, 25 labels receive four states each and 52 receive three. The corresponding distances are 0.1345 and 0.0659. These values describe a uniform input to the decoder. The fitted circuits generally produce nonuniform basis probabilities.

\subsection{Fitting the classifier}
\subsubsection{Typed Decisions}
Two feature blocks encode numerical indicators and lexical evidence for each workflow. Customer-service indicators include account attributes and patterns associated with repeated charges, refunds, outages and cancellations. The encoder combines the blocks, folds them into $D-8$ coordinates, normalizes the result and applies an orthonormal discrete cosine transform. The remaining coordinates contain the reference amplitude and seven zeros.

A centered multi-output ridge fit supplies the initial class directions. Spectral reweighting, projection and completion of the row Gram matrix produce orthonormal rows. Successive Householder reflections map these rows to signed basis vectors. Validation determines whether a subsequent cross-entropy refinement improves the selection criterion. Appendix~\ref{app:fit} details the procedure.

\subsubsection{Text classification}
For AG News, term frequency--inverse document frequency (TF--IDF) weights and a truncated singular value decomposition (SVD) produce a low-dimensional document representation \cite{deerwester90}. For Banking77, signed feature hashing maps words and character trigrams to fixed coordinates \cite{weinberger09}. Both encoders center and normalize the features before adding the reference amplitude. The seven-qubit comparison also exchanges the two encoder families across tasks.

Let $F$ contain the resulting $D-1$ feature coordinates per fitting example before reference insertion, and let $Y$ contain one-hot labels. For penalty $\lambda>0$, the text classifier uses
\begin{equation}
 B=(F^\top F+\lambda I)^{-1}F^\top Y .
\end{equation}
Set $v=\mathbf{1}/\sqrt K$ and compute the thin SVD of $(I-vv^\top)B^\top=L\Sigma V^\top$. With the first $K-1$ singular directions denoted by a subscript $-$, the matrix of class rows is
\begin{equation}
 C=[\,v\mid L_- V_-^\top\,] .
\end{equation}
If the contrast matrix has rank $K-1$, then $L_-L_-^\top=I-vv^\top$ and $CC^\top=I$. The procedure maps these rows to signed basis directions and checks the result numerically. Equation~\eqref{eq:born} still includes all $D$ coordinates. Training uses the dataset labels for each task.

\subsection{When a wider register preserves the decision}
\begin{proposition}[Zero-padding invariance]
\label{prop:padding}
Let $Jx=(x^\top,0,\ldots,0)^\top$ embed the original coordinates into the first $D$ positions of a larger register. If every reflection normal is extended as $Ju_i$ and the decoder retains the original label of each old index, the ideal class probabilities are unchanged.
\end{proposition}
\begin{proof}
Since $J^\top J=I$, each extended reflection satisfies
\begin{equation}
 [I-2(Ju_i)(Ju_i)^\top]J=J(I-2u_i u_i^\top).
\end{equation}
Applying this identity successively gives $U'Jx=JUx$. The new coordinates have zero probability, and the original indices keep their residues modulo $K$. Summing their squared amplitudes therefore gives Eq.~\eqref{eq:born}.
\end{proof}

For the text fit, padding $F$ with zero columns appends zero rows to $B$ at fixed $\lambda$. At contrast rank $K-1$, the product $L_-V_-^\top$ is the unique partial polar factor on the nonzero singular subspaces. It acquires only zero columns. The successive reflections then preserve the embedding if the same sign choices are made. Refitting can still change the selected hyperparameters, so the experiment checks the stored normals directly. Noise that populates the extra coordinates also falls outside the proposition.

\subsection{Logical circuit cost}
\begin{proposition}[Gate counts for the dense implementation]
For a real loader based on cyclic Gray codes and a zero-state phase flip implemented by a Walsh expansion, one input loader and $K$ reflections emit
\begin{equation}
\begin{aligned}
N_{R_y}&=(2K+1)(D-1),\\
N_{R_z}&=K(D-1),\\
N_{\mathrm{CX}}&=(3K+1)(D-2).
\end{aligned}
\label{eq:gates}
\end{equation}
The circuit also uses $w$ terminal measurements.
\end{proposition}
\begin{proof}
At level $\ell=0,\ldots,w-1$, the input loader emits $2^\ell$ rotations about the $y$ axis. The Gray code contributes $2^\ell$ controlled-X (CX) gates for $\ell>0$ and none at level zero. Summing gives $D-1$ rotations and $D-2$ CX gates. The zero-state phase flip has the same counts with rotations about the $z$ axis. If $A(u_i)|0^w\rangle$ encodes $u_i$, then conjugating the zero-state sign flip by $A(u_i)$ yields $H_i$ up to a global phase. Each reflection therefore uses two loaders and one phase flip. Adding the input loader gives Eq.~\eqref{eq:gates}.
\end{proof}

These are emitted counts before transpilation, routing or gate cancellation. They describe a particular construction, with no claim of optimality. Synthesis can incorporate the coupling graph when constructing state preparation circuits and isometries \cite{yang24}. The implementation here fixes the logical circuit before routing, which allows the same gate sequence to be tested on two graphs. For fixed $K$ and $D>2$, adding a qubit increases the CX count by a factor of $(2D-2)/(D-2)$. At eight qubits, increasing the label count from four to 77 multiplies the CX count by $232/13$, even though the register size stays fixed.

\subsection{Sampling and calibration}
The quantity being estimated determines the relevant sampling scale. In quantum kernel methods, concentration can make distinct kernel entries difficult to resolve \cite{thanasilp24}. For a fixed decision circuit, the relevant separation is the probability gap between the two leading classes.

For $S$ independent shots, let $N\sim\mathrm{Multinomial}(S,p)$ and $\hat p=N/S$. The predicted label is the unique mode of $N$. A tie returns an abstention and receives zero credit. Suppose the ideal distribution has a unique mode $y^*$ with gap $\Delta=p_{y^*}-\max_{y\ne y^*}p_y$. For a rival $y$, the variable $\mathbf{1}\{Y=y^*\}-\mathbf{1}\{Y=y\}$ lies in $[-1,1]$ and has mean at least $\Delta$. Applying Hoeffding's inequality \cite{hoeffding63} and summing over rivals gives
\begin{equation}
 \Pr(\hat y\ne y^*)\le
 \min\{1,(K-1)\exp(-S\Delta^2/2)\}.
 \label{eq:shot}
\end{equation}
The event includes a tie. The bound concerns recovery of the ideal mode, which can itself disagree with the benchmark label.

Top-label expected calibration error (ECE) compares the maximum sampled fraction with empirical accuracy in 15 equal-width bins. Each absolute difference receives weight equal to the fraction of predictions in its bin. For the text tasks, temperature $T\in[0.05,10]$ minimizes validation log loss using the ideal distributions. At evaluation, the scaled confidence is the largest component of the normalized vector with entries $\max(\hat p_y,10^{-12})^{1/T}$. Temperature scaling preserves the predicted label \cite{guo17}. ECE summarizes binned confidence and does not replace a proper scoring rule for the entire distribution \cite{gneiting07}. It also depends on the bin boundaries \cite{silva23}. The same boundaries are used for the raw and scaled scores.

\section{Experimental design}
\label{sec:design}
\subsection{Typed Decisions}
The synthetic benchmark covers agent traces, customer service, invoice processing and security incidents \cite{typed26}. Each case has five questions. Labels and reference probabilities come from a labeling model. Accuracy therefore measures agreement with the benchmark labels. No independent human adjudication was available.

Within each workflow, a permutation of the 300 training cases with seed 411 assigned 192 cases to fitting, 48 to validation and 60 to development. The official test partition contains another 100 cases per workflow, yielding 400 cases and 2,000 decisions. Previous analyses had examined both evaluation partitions. All comparisons are exploratory.

The primary models use the benchmark probability vectors as soft targets at six, seven and eight qubits. An additional eight-qubit model uses one-hot benchmark labels. A smaller pilot uses cached Laya probabilities for 24 fitting and eight validation cases per workflow. The limited sample size in this pilot prevents a direct attribution of performance differences to the supervision source.

For each soft-target model, the linear comparator uses the same fitting cases, features, targets and ridge penalty as the circuit initialization. The validation procedure selects the configuration for the circuit, so the comparator does not receive an independent hyperparameter search. A separate comparison uses the unique mode of the Laya specialist on each question. Teacher agreement and benchmark accuracy measure different outcomes.

\subsection{Text classification}
AG News contains four topics \cite{zhang15}, and Banking77 contains 77 banking intents \cite{casanueva20}. For each task, a pseudorandom shuffle with seed 411 reserves 400 training examples for validation and temperature fitting. The remaining training examples determine the features and classifier. The same random stream selects the first 400 examples from the official test set. A second draw with seed 921 selects 400 more from the unused test indices.

All widths use the same panel indices. Each pooled score weights all 800 examples equally. Earlier seven-qubit comparisons used 10,000 paired row resamples of the first panel with seed 411. The seven-qubit AG News comparison uses aggregate results. For Banking77, the analysis pairs sampled results by test index and ideal predictions across the full test set.

\subsection{Banking77 controls}
The experiment uses 9,603 fitting examples, 400 validation examples and 3,080 official test examples, with 40 test examples per intent. The initial analysis compares three configurations. Section~\ref{sec:ten} extends this design to ten qubits. The first uses seven qubits and 127 buckets. The second fits an eight-qubit circuit to the same 127 features followed by 128 zeros. The third uses all 255 feature coordinates at eight qubits. All three validation searches selected $\lambda=10$ and $a=0.35$.

Three classical classifiers use the same split, signed hashes, fitting-set means and normalized features at 127 and 255 buckets. Each family selects its own configuration by validation accuracy. The searches differ in size (Appendix~\ref{app:fit}). The comparison uses the largest class probability from the direct evaluator to select the ideal circuit label without shot noise. All exports identify the same dataset revision and file checksums. Circuit exports include test indices. The classical arrays follow the official test order according to the evaluation code.

For the full test set, seven paired contrasts compare the two eight-qubit encodings and each classical family with the circuit at both bucket counts. The two-sided exact McNemar test compares wins with losses under a binomial null probability of one half, conditional on their sum. Holm adjustment covers these seven tests. Pointwise 95\% percentile intervals use 10,000 paired bootstrap draws, resampling 40 rows within each intent. They condition on the fitted models and the balanced intent mix. All comparisons are exploratory because the test set had already been examined.

\subsection{Execution and uncertainty}
For the archived accuracy experiments, Qiskit Aer simulated the original logical circuits on a CPU using a noiseless statevector backend. Each sampled decision used 4,096 shots, with no postselection. The simulator also supplied premeasurement probabilities for comparison with the direct calculation in Eq.~\eqref{eq:born}. Only measured counts determined the sampled predictions.

For Typed Decisions, a paired bootstrap resampled 100 cases with replacement within each workflow, keeping all five questions together and matching the case indices across models. The reported intervals use the 2.5th and 97.5th percentiles of 10,000 resamples with seed 8041 \cite{efron79}. They condition on the fitted models and recorded draws. Separately, 128 multinomial resamples of the frozen probability vectors (seed 9401) estimate the variability from sampling alone. These resamples involve no refitting or additional gate execution.

\subsection{Compilation and routing protocol}
\label{sec:routing}

The engineering panel uses frozen soft-target checkpoints from the public implementation \cite{qcenn}. For each workflow the first official Parquet row supplies the same input to all five questions at each width. This gives 60 bound circuits from four cases, 20 schemas and three widths. The sample covers all schemas, with six binary, eleven four-class and three five-class decisions per width. The panel measures implementation costs. All estimates of benchmark accuracy still use the full evaluation sets.

Both targets use the gate set $\{R_z,\sqrt{X},X,\mathrm{CZ}\}$, where CZ denotes controlled-$Z$. One target allows any qubit pair. The other restricts gates to the induced subgraph of the first $w$ entries of $(1,2,3,4,5,16,6,7)$ in the IBM Fez snapshot \cite{fez}. In physical numbering this graph is a chain with one branch from 3 to 16. The construction excludes spare routing qubits. Qiskit 2.6.1 uses optimization level 2 with seed 411 for the unrestricted target and SABRE layout and routing \cite{sabre} with seeds 411, 921 and 1709 for the restricted target. The mapping depends on connectivity alone. Error-aware allocation can also use calibrated error rates to choose the initial layout \cite{lecompte23}. Here those rates enter only the noise model, keeping the layout fixed across error scales.

The compiler audit covers 240 outputs. It reverses the final wire permutation using the measurement instructions, then compares every basis probability with the direct evaluator before pooling. A TV distance above $10^{-8}$ triggers a separate level-1 check. All level-2 circuits remain in the cost summaries. Total depth includes measurement. Two-qubit depth counts layers of two-qubit gates alone. The comparison uses the same native basis on both targets because a logical CX count alone cannot separate routing overhead from basis conversion. Compiler choice also matters. Meijer van de Griend found that the relative gate counts of two compilation strategies changed with circuit length \cite{meijer25}. The comparisons here therefore use a single compiler version.

\subsection{Local errors and readout}
\label{sec:noise}

For each width the first checkpoint of each class count supplies a probe. These are the agent review flag, the agent action and the customer-service action. Each uses the restricted circuit compiled with seed 411. Qiskit Aer 0.18.2 propagates a density matrix for three gate-error scales on each of the nine circuits. The experiment evaluates exact class distributions under the specified channels. The small panel cannot estimate test-set accuracy under noise.

The archived Fez properties dated February 26, 2025 supply gate-specific error rates and two conditional bit-flip probabilities per site. The proxy interprets each reported gate error $r$ as an average infidelity \cite{fidelity}. After each $X$, $\sqrt X$ or CZ on a subsystem $A$ of dimension $d$, the simulator applies
\begin{equation}
 \mathcal D_A(\rho)=(1-\eta)\rho+
 \eta\,\frac{I_A}{d}\otimes\operatorname{Tr}_A\rho,
 \qquad \eta=\frac{d}{d-1}\,s r .
 \label{eq:localnoise}
\end{equation}
The scale $s$ takes values $0.01$, $0.1$ and $1$. Virtual $R_z$ rotations are ideal. Independent asymmetric readout channels act in physical wire order before the inverse permutation and class pooling. Readout rates stay fixed across the sweep, including a separate readout-only control. The model omits idle relaxation, leakage, crosstalk, drift and correlated errors. It characterizes sensitivity to one channel family and carries no claim of reproducing a device run.

\subsection{Shot budget and CPU timing}
At each width, 128 independent multinomial draws per decision and budget use $S\in\{64,256,1024,\allowbreak 4096,\allowbreak 16384,65536\}$. Each replicate covers all 2,000 official decisions. The random generator resets at each width with seed 9401 for 4,096 shots and $9401+S$ otherwise. A change includes either a different predicted label or a tie. These draws use the stored noiseless probabilities and do not resample the fitted parameters.

Software benchmarks distinguish circuit creation, manipulation and compilation \cite{nation25}. The timing experiment separates assembly from simulation because the fixed reflection sequence can be reused across inputs.

Timing uses one thread for the numerical kernels on a virtualized Intel Xeon Platinum 8573C CPU. The four stages are host preprocessing from the serialized state, direct probability evaluation on the encoded vector, circuit assembly with a cached reflection sequence, and execution of the assembled logical circuit on noiseless Aer with 4,096 shots and decoding. Direct evaluation and circuit execution are alternative computations. The former returns exact probabilities and the latter returns counts. Each stage has one warm-up followed by seven timed blocks per circuit. A block comprises 100 calls for preprocessing and direct evaluation or one call for assembly and simulation. The reported medians first average within each block, then take the median across blocks for each circuit and across the 20 circuits at each width. Offline fitting, file loading, suffix synthesis, routing and service queues are excluded.

\section{Predictive performance}
\subsection{Register width and predictive accuracy}

Table~\ref{tab:typed} compares the sampled mode, the ideal mode and the matched linear prediction. Seven qubits yielded 1,457 correct answers and eight yielded 1,455. The paired difference of 0.10 percentage points had a 95\% interval of $[-1.35,1.50]$ percentage points. This interval permits differences in either direction. No equivalence margin was specified. The corresponding six-qubit minus eight-qubit contrast was $-2.00$ percentage points, with an interval of $[-3.50,-0.45]$.

\begin{table}[htbp]
\centering
\small
\setlength{\tabcolsep}{5pt}
\caption{Typed Decisions with soft targets. Accuracy uses 2,000 official decisions. The last column gives the sampled circuit accuracy minus the ridge accuracy in percentage points, with a paired 95\% case bootstrap interval. Each ridge fit uses the features of its own width.}
\label{tab:typed}
\begin{tabular}{crrrrr}
\toprule
Qubits & Correct & Sampled (\%) & Ideal (\%) & Ridge (\%) & Difference [95\% interval]\\
\midrule
6 & 1,415 & 70.75 & 71.25 & 72.90 & $-2.15\;[-3.40,-0.85]$\\
7 & 1,457 & 72.85 & 72.80 & 73.20 & $-0.35\;[-1.75,1.00]$\\
8 & 1,455 & 72.75 & 73.70 & 74.30 & $-1.55\;[-2.75,-0.35]$\\
\bottomrule
\end{tabular}
\end{table}

Ridge regression had higher observed accuracy at every width. At seven qubits the interval for the paired difference included zero. At six and eight qubits the intervals lay below zero. The exploratory intervals do not adjust for multiple comparisons. The ideal classifier also fell short of ridge by 0.40 percentage points at seven qubits and 0.60 points at eight.

\begin{figure}[htbp]
\centering
\includegraphics[width=\linewidth]{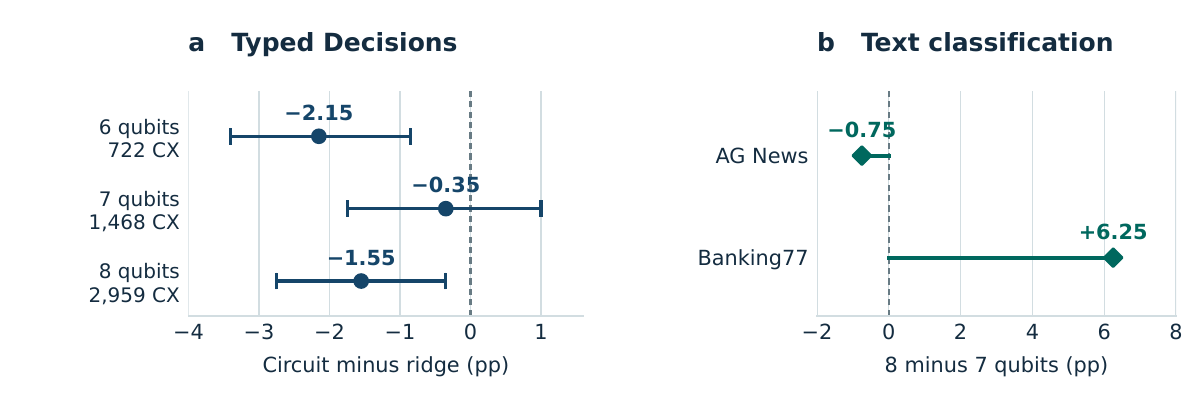}
\caption{Sampled accuracy relative to the matched ridge classifier on Typed Decisions (left) and changes in text accuracy from seven to eight qubits (right). Horizontal intervals on the left use paired case resampling. Text estimates pool two disjoint panels per task. The text protocols also change the number of input features.}
\label{fig:accuracy}
\end{figure}

The clearest difference between the two wider circuits was the logical cost. Seven qubits required a mean of 1,467.9 CX gates per decision, compared with 2,959.1 at eight, a reduction of 50.4\%. Mean depth fell from 5,703.75 to 2,786.25. Figure~\ref{fig:accuracy} relates the accuracy differences to the observed gate counts. In the figure, pp denotes percentage points.

\subsection{Where the accuracy difference arises}

The archived predictions allow a comparison at three successive stages. The first compares the linear scores with the ideal probabilities of the initial reflection circuit. The second measures the effect of validation-based refinement, which can retain the initial circuit. The third replaces the selected model's exact probabilities with measured counts. The three differences sum to the sampled accuracy minus the ridge accuracy.

At eight qubits, ridge regression classified 1,486 decisions correctly. The initial circuit classified 1,483 correctly, the selected circuit classified 1,474 correctly under ideal evaluation, and the sampled circuit classified 1,455 correctly. Sampling therefore accounted for 19 of the 31 fewer correct decisions in this run. At six qubits, the largest decrease instead occurred during refinement. At seven qubits, the initial circuit scored 12 fewer correct answers than ridge. Refinement and sampling increased that count by four and one, respectively. Appendix~\ref{app:typed} reports intervals for each comparison. These differences describe successive predictors on the same examples and do not identify independent causal effects.

\subsection{When sampling changes the prediction}
\label{sec:sampling}
Using ideal probabilities reverses the observed ordering of the seven- and eight-qubit circuits. Table~\ref{tab:sampling} separates gains and losses from sampling. At eight qubits, sampling converted 40 correct ideal predictions into errors and corrected 21 ideal errors. At seven qubits, errors and corrections nearly balanced. These counts explain how an 18-decision advantage for eight qubits under the ideal law became a two-decision deficit in the recorded run.

\begin{table}[htbp]
\centering
\small
\setlength{\tabcolsep}{5pt}
\caption{Changes from ideal to sampled predictions on 2,000 decisions. Loss and gain count changes in correctness. Other changes switch between two incorrect answers or from an error to an abstention.}
\label{tab:sampling}
\begin{tabular}{crrrr}
\toprule
Qubits & Changes & Loss & Gain & Net gain\\
\midrule
6 &80&38&28&$-10$\\
7 &64&27&28&$+1$\\
8 &75&40&21&$-19$\\
\bottomrule
\end{tabular}
\end{table}

The probability gap in Eq.~\eqref{eq:shot} helps locate these changes. In a post hoc comparison, 69 of the 300 eight-qubit decisions with $\Delta<0.02$ changed mode or tied after sampling. Only six of the other 1,700 did so. The threshold describes this sample and was never used to select a classifier or alter its predictions.

Over 128 resamples, mean accuracy was 72.72\% at seven qubits and 73.15\% at eight, with standard deviations of 0.32 and 0.37 percentage points. The small gap observed in a single run is therefore sensitive to the sampled counts. Variation across training runs remains unmeasured.

\subsection{Agreement with the specialist}

The eight-qubit soft-target model agreed with Laya on 80.00\% of the official decisions, with a paired case bootstrap interval of $[78.20,81.85]$\%. Its mean TV distance from the teacher distribution was 0.177. No configuration met both project criteria for fidelity. These required a lower agreement bound of at least 80\% and mean TV at most 0.10.

The distinction between agreement and accuracy is visible in the hard-target model. It agreed with Laya on 80.45\% of decisions but matched the benchmark labels on 71.60\%. The smaller pilot trained on Laya probabilities reached 77.55\% agreement and 66.75\% accuracy. The specialist itself scored 76.65\% against the benchmark. In customer service, its accuracy exceeded that of the eight-qubit soft-target model by 9.20 percentage points. Appendix~\ref{app:typed} gives the workflow breakdown.

\subsection{Text classification across widths}

Table~\ref{tab:text} reports the two test panels separately. The revised seven-qubit AG News classifier gained 49.25 percentage points over the earlier version on the original panel. The Banking77 gain was 14.75 points. The archived paired bootstrap intervals for these gains were $[43.25,55.25]$ and $[10.50,19.00]$ points, respectively. Both comparisons reflect changes in the representation and the fitted transformation on previously examined data.

\begin{table}[htbp]
\centering
\small
\setlength{\tabcolsep}{5pt}
\caption{Text accuracy (\%) at 4,096 shots per example. Each panel contains 400 examples. Parentheses give correct counts for the selected representations. A dash indicates a panel without a reported result.}
\label{tab:text}
\begin{tabular}{llrrr}
\toprule
Task & Model & Original & Additional & Pooled\\
\midrule
AG News & Earlier 7q &33.00&---&---\\
&7q, revised hash &55.00&58.75&56.88\\
&7q, TF--IDF/SVD &82.25 (329)&85.75 (343)&84.00\\
&8q, TF--IDF/SVD &82.25 (329)&84.25 (337)&83.25\\
\midrule
Banking77 & Earlier 7q &48.00&---&---\\
&7q, TF--IDF/SVD &62.75&63.25&63.00\\
&7q, 127 buckets &62.75 (251)&64.25 (257)&63.50\\
&8q, 127 buckets &62.75 (251)&64.25 (257)&63.50\\
&8q, 255 buckets &69.25 (277)&70.25 (281)&69.75\\
\bottomrule
\end{tabular}
\end{table}

At seven qubits, TF--IDF/SVD classified 217 more AG News examples correctly than the revised hash encoder across the two panels. The two encoders differed by 0.50 points on Banking77. With TF--IDF/SVD, the eight-qubit AG News circuit answered six fewer questions correctly on the sampled panels. Its ideal accuracy on all 7,600 test examples rose from 85.72\% to 86.46\%. The projection rank changed with width, and the sampled panels cover only part of the full test set.

\subsection{Separating feature dimension from register width}
\label{sec:banking}
At 127 buckets, the seven-qubit and padded eight-qubit models agreed on all 3,080 ideal predictions. Each classified 2,011 examples correctly. The fitting means matched on the original coordinates, and corresponding entries of the reflection normals differed by at most $1.32\times10^{-15}$. All appended entries were zero. These observations explain the agreement through Proposition~\ref{prop:padding}. The nominal increase in basis states per label did not change the occupied part of the register.

\begin{table}[htbp]
\centering
\footnotesize
\setlength{\tabcolsep}{2.2pt}
\caption{Banking77 results on all 3,080 test examples. Circuit results use ideal probability modes. Each row compares the listed classifier with the reference in column three. Wins and losses count examples classified correctly by only the listed model or only the reference, respectively. Differences and pointwise paired intervals are in percentage points. The identical 127-bucket predictions require no separate test.}
\label{tab:bank}
\begin{tabular}{rllrrrrcr}
\toprule
Buckets & Classifier & Reference & Correct & Accuracy (\%) & Wins & Losses & Difference [95\% interval] & Holm $p$\\
\midrule
127 & 7q circuit & --- & 2,011 & 65.29 & --- & --- & --- & ---\\
127 & 8q padded & 7q, 127 & 2,011 & 65.29 & 0 & 0 & 0.00 & ---\\
255 & 8q circuit & 8q, 127 & 2,181 & 70.81 & 377 & 207 & $+5.52\ [4.03,6.98]$ & $5.66\times10^{-12}$\\
\midrule
127 & Ridge & 7q, 127 & 2,048 & 66.49 & 265 & 228 & $+1.20\ [-0.13,2.53]$ & 0.105\\
127 & Linear SVM & 7q, 127 & 2,473 & 80.29 & 541 & 79 & $+15.00\ [13.60,16.43]$ & $<10^{-75}$\\
127 & Logistic regression & 7q, 127 & 2,477 & 80.42 & 563 & 97 & $+15.13\ [13.67,16.62]$ & $<10^{-75}$\\
255 & Ridge & 8q, 255 & 2,312 & 75.06 & 276 & 145 & $+4.25\ [3.05,5.45]$ & $3.39\times10^{-10}$\\
255 & Linear SVM & 8q, 255 & 2,647 & 85.94 & 523 & 57 & $+15.13\ [13.73,16.49]$ & $<10^{-75}$\\
255 & Logistic regression & 8q, 255 & 2,652 & 86.10 & 538 & 67 & $+15.29\ [13.86,16.69]$ & $<10^{-75}$\\
\bottomrule
\end{tabular}
\end{table}

\begin{figure}[htbp]
\centering
\includegraphics[width=.71\linewidth]{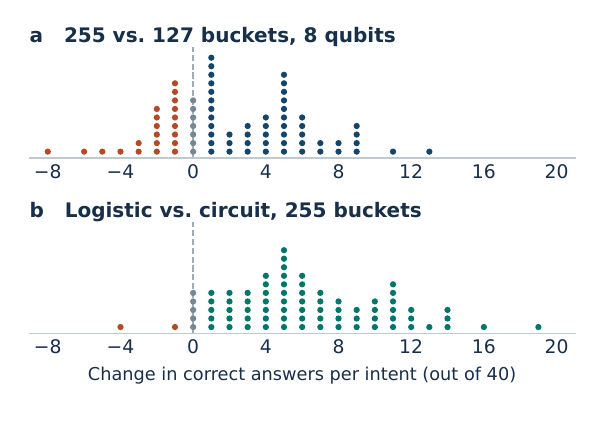}
\caption{Banking77 differences by intent. Each dot represents one of 77 intents. Stacks count intents with the same change. Positive values favor (a) the larger hash representation or (b) logistic regression. Both comparisons use ideal circuit predictions.}
\label{fig:intents}
\end{figure}

With the register fixed at eight qubits, changing the hash modulus from 127 to 255 and refitting the circuit corrected 377 errors and introduced 207. The net gain was 170 correct decisions, or 5.52 percentage points (Table~\ref{tab:bank}). The gain varied across intents. Accuracy rose for 49 intents, stayed constant for seven and fell for 21 (Fig.~\ref{fig:intents}). Changing the modulus reassigns tokens to buckets, so the experiment measures the effect of rehashing and refitting together.

The 800 sampled examples allow a separate comparison of ideal and sampled accuracy. On these rows, increasing the bucket count at eight qubits raised the ideal score from 525 to 557 correct decisions, a gain of 4.00 points. With 4,096 shots each, the corresponding counts were 508 and 558. The 6.25-point sampled gain comprises 112 corrections and 62 regressions. At 127 buckets, both widths produced identical counts with the same simulator seeds. These paired runs do not constitute independent replications.

\subsection{Classical comparisons on the same features}
Logistic regression reached 86.10\% with 255 buckets, 15.29 points above the ideal circuit. It answered 538 examples correctly that the circuit missed, while the circuit alone answered 67 correctly. Logistic regression had more correct predictions on 70 intents, tied on five and had fewer on two. The linear support vector machine (SVM) reached 85.94\%. Ridge regression showed a smaller gap. Its interval included zero at 127 buckets and excluded zero at 255. Since these comparisons already use the ideal circuit distribution, sampling error cannot account for these gaps.

\subsection{Circuit depth and classical storage}

Table~\ref{tab:cost} shows two distinct costs that register width obscures. The eight-qubit AG News model stores a 129.84 MB encoder for a 14.57 kB classifier checkpoint. Banking77 has no separate encoder file, but its eight-qubit circuit has depth 113,308. The 58,928 CX gates in that circuit agree with Eq.~\eqref{eq:gates}. At the same width, the four-class AG News circuit uses 3,302 CX gates. Even with only 127 buckets, the dense eight-qubit implementation emitted 58,928 CX gates, compared with 29,232 at seven qubits. The extra gates implement an embedding that could be omitted in the ideal calculation. These are counts before optimization, not lower bounds on the cost of the classifier.

\begin{table}[htbp]
\centering
\small
\setlength{\tabcolsep}{4pt}
\caption{Text resource costs before transpilation. Counts include the input loader and all reflections. File sizes use decimal units. Hash centering statistics reside in the checkpoint. The seven-qubit Banking77 size uses the replayed checkpoint.}
\label{tab:cost}
\begin{tabular}{lrrrrr}
\toprule
Task & Qubits & Checkpoint (kB) & Encoder (MB) & Depth & CX gates\\
\midrule
AG News &7&7.90&68.40&3,108&1,638\\
AG News &8&14.57&129.84&6,363&3,302\\
AG News &10&51.44&498.48&26,113&13,286\\
Banking77, 127 buckets &7&81.42&0&55,303&29,232\\
Banking77, 127 or 255 buckets &8&161.29&0&113,308&58,928\\
Banking77, 255 or 1,023 buckets &10&640.53&0&465,500&237,104\\
\bottomrule
\end{tabular}
\end{table}

\subsection{Confidence calibration}

Temperature scaling reduced ECE at both widths on both panels of both tasks (Table~\ref{tab:cal}). After scaling, the ten-qubit model had lower ECE on Banking77 and higher ECE on AG News than the eight-qubit model. The AG News optimum was close to the lower search limit of 0.05. Consequently, the reported value gives little information about the shape of the loss below that boundary. The same 400 validation examples informed both model selection and temperature fitting. A separate calibration set would help quantify sensitivity to this reuse.

\begin{table}[htbp]
\centering
\small
\setlength{\tabcolsep}{5pt}
\caption{Text calibration at eight and ten qubits with 255 and 1,023 features, respectively. Temperatures were estimated on validation data. Each test row contains 400 examples.}
\label{tab:cal}
\begin{tabular}{llrrr}
\toprule
Task & Panel & Raw ECE & Scaled ECE & $T$\\
\midrule
AG News (8) & First &0.5437&0.0808&0.0500\\
& Second &0.5628&0.0754&0.0500\\
Banking77 (8) & First &0.6431&0.0563&0.1542\\
& Second &0.6529&0.0567&0.1542\\
\midrule
AG News (10) & First &0.5566&0.1589&0.0500\\
& Second &0.5534&0.1417&0.0500\\
Banking77 (10) & First &0.6993&0.0395&0.1674\\
& Second &0.6894&0.0493&0.1674\\
\bottomrule
\end{tabular}
\end{table}

\subsection{A ten-qubit test of the feature effect}
\label{sec:ten}
Does the same pattern persist when the register grows by two more qubits? A separate exploratory experiment refitted the Banking77 classifier at ten qubits, first with 255 hash buckets and 768 zeros, then with 1,023 buckets. Both fits used the original split and search grid. Validation selected $a=0.35$ in both runs and penalties of 10 and 100, respectively. All 3,080 ideal decisions at 255 buckets matched the eight-qubit refit. The largest absolute difference in any class probability was below $5\times10^{-16}$.

\begin{table}[htbp]
\centering
\small
\setlength{\tabcolsep}{5pt}
\caption{Banking77 follow-up. Accuracy (\%) on the full test set and two disjoint 400-example panels. Only the ideal column uses exact probabilities. All other columns use 4,096 shots per example.}
\label{tab:ten}
\begin{tabular}{@{}rrrrrr@{}}
\toprule
& & \multicolumn{2}{c}{Full test} & \multicolumn{2}{c}{Panels}\\
\cmidrule(lr){3-4}\cmidrule(l){5-6}
Qubits & Buckets & Ideal & Sampled & First & Second\\
\midrule
8 & 255 & 70.81 & 69.58 & 69.25 & 70.25\\
10 & 255 & 70.81 & 69.58 & 69.25 & 70.25\\
10 & 1,023 & 75.62 & 74.68 & 75.75 & 74.75\\
\bottomrule
\end{tabular}
\end{table}

At ten qubits (Table~\ref{tab:ten}), rehashing and refitting corrected 282 errors and introduced 134. Ideal accuracy rose by 4.81 percentage points (paired 95\% interval $[3.51,6.04]$). With finite sampling, the classifier gained 157 correct answers, from 2,143 to 2,300 (5.10 points, $[3.83,6.33]$). The intervals use 10,000 paired within-intent resamples with seed 411. They describe the fitted models and recorded draws. This follow-up falls outside the original family of seven tests.

The full-test sampling run used the direct evaluator to compute final amplitudes and Qiskit Aer to sample basis states. It retained the original seeds on the two panels and used a separate stream for the remaining 2,280 examples. Tied modes counted as errors. All 800 eight-qubit histograms matched the archive. For each ten-qubit configuration, the full gate sequence reproduced the histograms on the first five examples of each panel. The maximum total variation distance between the circuit and direct basis distributions was below $1.6\times10^{-12}$ across these 20 checks.

Logistic regression on the same 1,023 features classified 2,744 examples correctly (89.09\%). Validation selected $C=10$ with class balancing. The linear SVM ($C=1$, uniform weights) reached 88.99\% and ridge classification ($\alpha=1$) reached 79.90\%. The 13.47-point gap to the ideal circuit shows that the added features also benefit a linear decision rule. The experiment changes the hash collisions and refits the classifier together, so it cannot attribute the gain to fewer collisions alone.

\subsection{How sampling affects the AG News comparison}
On AG News, increasing the SVD rank from 255 to 1,023 while expanding the register from eight to ten qubits raised ideal accuracy from 86.46\% to 89.14\% (6,571 versus 6,775 of 7,600). The paired gain was 2.68 points, with a 95\% interval of $[2.12,3.25]$ from 10,000 within-topic resamples. At 4,096 shots, the same comparison yielded 83.28\% and 83.13\% (6,329 versus 6,318 correct). The interval for the sampled change, $[-0.83,0.58]$ points, includes zero. The full-test run used the same terminal sampling protocol as Banking77. A separate gate simulation reproduced all 800 ten-qubit panel histograms, with 331 and 330 correct decisions.

The median gap between the two largest class probabilities narrowed from 0.0297 to 0.0226. Sampling changed the ideal decision on 618 examples at eight qubits and 853 at ten, counting ties as changes. To measure sensitivity to the shot budget, 128 independent multinomial draws per input and budget used the frozen class probabilities. Table~\ref{tab:moreShots} shows that the ten-qubit AG News model recovered much of its ideal gain at 16,384 shots. The higher rank also increased encoder storage from 129.84 to 498.48 MB. This comparison varies rank and width together.

\begin{table}[htbp]
\centering
\small
\setlength{\tabcolsep}{5pt}
\caption{Mean full-test accuracy (\%) over 128 multinomial repetitions per budget. The repetitions vary only measurement sampling. They reuse the fitted models and test examples.}
\label{tab:moreShots}
\begin{tabular}{@{}lrrrr@{}}
\toprule
Task & Qubits & 4,096 & 16,384 & 65,536\\
\midrule
AG News & 8 & 83.38 & 85.68 & 86.23\\
AG News & 10 & 83.04 & 87.73 & 88.83\\
Banking77 & 8 & 69.35 & 70.35 & 70.71\\
Banking77 & 10 & 74.47 & 75.35 & 75.59\\
\bottomrule
\end{tabular}
\end{table}

\section{Engineering results}
\label{sec:eng}

\subsection{The cost of restricted connectivity}
Table~\ref{tab:route} compares the two compilation targets. Restricting connectivity increased the mean number of CZ gates by factors of 1.92, 2.24 and 2.24 at six, seven and eight qubits, respectively. Relative to eight qubits, seven qubits reduced the routed CZ count by 50.6\% and the total routed depth by 51.9\%. Across the three routing seeds the mean count ranged from 3,254 to 3,290 at seven qubits and from 6,517 to 6,728 at eight. Seed variation in this panel was small compared with the difference between widths.

\begin{table}[htbp]
\centering
\small
\setlength{\tabcolsep}{5pt}
\caption{Mean compiled costs by connectivity. Each width uses 20 bound circuits. Restricted means pool three routing seeds. Depth$_2$ counts two-qubit layers.}
\label{tab:route}
\begin{tabular}{clrrr}
\toprule
Qubits & Connectivity & CZ & Depth & Depth$_2$\\
\midrule
6 & Complete & 711.7 & 2,890.8 & 676.2\\
  & Restricted & 1,369.3 & 3,630.3 & 1,059.7\\
7 & Complete & 1,457.3 & 6,008.9 & 1,404.0\\
  & Restricted & 3,267.0 & 7,607.0 & 2,386.2\\
8 & Complete & 2,948.5 & 12,284.9 & 2,866.8\\
  & Restricted & 6,610.5 & 15,811.8 & 4,638.3\\
\bottomrule
\end{tabular}
\end{table}

Of 240 compiled circuits, 236 agreed with the analytical basis probabilities to within $10^{-12}$ in TV distance. All four compilations of the eight-qubit invoice order-matching question exceeded the $10^{-8}$ audit threshold. The largest discrepancy was $5.29\times10^{-8}$ before pooling and $2.60\times10^{-8}$ after pooling. The predicted label did not change. Recompiling these four circuits at level 1 reduced the maximum discrepancy below $3\times10^{-14}$. This check locates the discrepancy in the compilation workflow without identifying a particular compiler pass.

\subsection{Sampling accuracy and mode stability}
\begin{figure}[htbp]
\centering
\includegraphics[width=\linewidth]{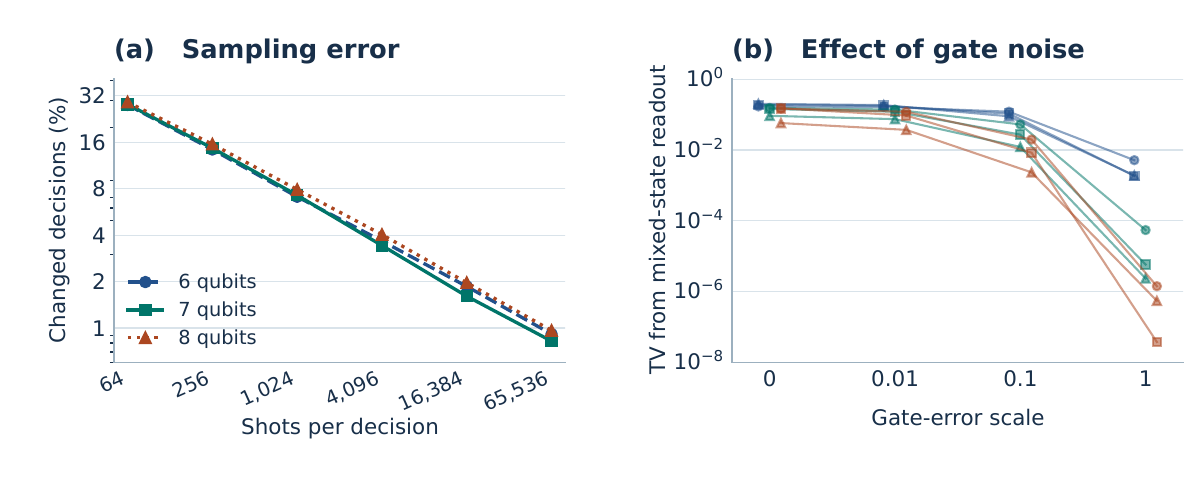}
\caption{Sampling and gate noise affect different quantities. (a) Mean disagreement with the noiseless mode across 128 draws on 2,000 decisions per width. Ties count as changes. (b) Distance between the class distribution before readout error and the distribution induced by a maximally mixed register. Colors indicate the same widths in both panels. In (b), circles, squares and triangles denote two, four and five labels. The horizontal positions represent four discrete error settings with offsets for visibility. Both vertical axes are logarithmic.}
\label{fig:engineering}
\end{figure}

Figure~\ref{fig:engineering}(a) shows how often a finite sample changes the ideal decision. At eight qubits, increasing the budget from 64 to 4,096 shots reduced the mean change rate from 29.13\% to 4.04\% and raised mean accuracy from 60.47\% to 73.15\%. Another sixteenfold increase to 65,536 shots reduced the change rate to 0.96\% but raised accuracy by only 0.40 percentage points. At seven qubits the corresponding final increase in accuracy was 0.14 points. Recovering the model's preferred label more often has limited value when that label is wrong.

\subsection{Loss of input information under gate noise}
Table~\ref{tab:noise} separates readout error from the additional distortion caused by gate noise. At the snapshot scale, mean TV distance from the ideal class distribution was numerically smallest for eight qubits. This observation alone could suggest greater robustness. A second reference distribution reveals why that interpretation would be misleading.

\begin{table}[htbp]
\centering
\small
\setlength{\tabcolsep}{5pt}
\caption{Mean TV distance from the ideal class distribution over three probes per width. All columns include the same asymmetric readout model for each circuit. The scale multiplies gate errors only.}
\label{tab:noise}
\begin{tabular}{crrrr}
\toprule
Qubits & Readout only & $s=0.01$ & $s=0.1$ & $s=1$\\
\midrule
6 &0.0064&0.0132&0.0809&0.1804\\
7 &0.0070&0.0192&0.0980&0.1278\\
8 &0.0089&0.0318&0.1063&0.1142\\
\bottomrule
\end{tabular}
\end{table}

A maximally mixed register assigns class $y$ the probability $u_y=(m+\mathbf{1}\{y<r\})/D$ under modulo decoding. This distribution depends only on the register and the label count. For five classes and eight qubits it is $(52,51,51,51,51)/256$. A preference for the first class can therefore survive even if the input contributes no information.

At $s=1$, the largest TV distance from $u$ across the three eight-qubit probes was $1.42\times10^{-6}$ before readout error. The corresponding maxima were $5.47\times10^{-5}$ at seven qubits and $0.00515$ at six. Each of the nine ideal distributions had a unique mode, yet the noisy outputs approached the decoder baseline [Fig.~\ref{fig:engineering}(b)]. Asymmetric readout can introduce further bias. For the eight-qubit four-class probe, readout increased the distance from $u$ from $3.77\times10^{-8}$ to 0.0105. More shots would estimate this biased distribution more precisely. They cannot recover the ideal law by themselves.

\begin{proposition}[Effect of unequal class occupancy]
Suppose $0<r<K$ and $p$ is the measured class law. If $\operatorname{TV}(p,u)<1/(2D)$, then every class assigned $m+1$ basis states has higher probability than every class assigned $m$ states.
\end{proposition}
\begin{proof}
For any label $j$, the singleton event gives $|p_j-u_j|\leq\operatorname{TV}(p,u)$. If $i<r\leq j$, then $p_i-p_j\geq 1/D-2\operatorname{TV}(p,u)>0$.
\end{proof}

The eight-qubit customer-service action probe illustrates this effect. Its ideal mode was class 2. At full modeled error, including readout, its TV distance from $u$ was 0.000131, below the threshold $1/512$. Class 0 is the only class with an extra basis state and therefore becomes the unique mode. Even infinitely many independent shots would recover that class under the specified noise model. An individual finite sample can still select a different label.

Repeated sampling of this circuit estimates the noisy distribution more precisely. Error mitigation methods can use additional circuits or a noise model to estimate ideal observables \cite{cai23}. For some circuit families, the number of noisy executions needed for mitigation grows rapidly with depth \cite{quek24}. The mode reversal above follows directly from the simulated probabilities and requires no assumption about mitigation cost.

\subsection{Timing and scaling}
Across widths, median time for the direct evaluator ranged from 33.9 to 42.3 microseconds per encoded input (Table~\ref{tab:cpu}). The small differences between widths are sensitive to interpreter and host overhead. At eight qubits the median simulator call and decoding time was 116.73 milliseconds, with an interquartile range across schemas of 63.47--146.52 milliseconds. The simulator performs gate evolution, sampling and host-side processing, whereas the direct evaluator exploits the known reflection structure. These measurements describe the software implementations on the test host. They support no inference about device latency.

\begin{table}[htbp]
\centering
\small
\setlength{\tabcolsep}{5pt}
\caption{Median CPU times in milliseconds per decision. Direct evaluation starts with encoded features. Aer starts with a bound logical circuit and includes count decoding.}
\label{tab:cpu}
\begin{tabular}{crrrr}
\toprule
Qubits & Encoding & Direct & Assembly & Aer\\
\midrule
6 &0.406 &0.0389 &1.412 &30.22\\
7 &0.472 &0.0339 &2.161 &76.01\\
8 &0.337 &0.0423 &5.230 &116.73\\
\bottomrule
\end{tabular}
\end{table}

At $K=77$, the ten-qubit circuits had depth 465,500 and used 237,104 logical CX gates per input, as predicted by Eq.~\eqref{eq:gates}. The corresponding twelve-qubit projection is 949,808 CX gates before routing. With $K$ fixed, both the emitted gate count and the cost of the direct evaluator grow as $2^w$. If $K$ grows in proportion to $D$, both grow as $4^w$. Reducing the number of active coordinates or exploiting structure in the reflections could change these costs.

\section{Discussion}

\subsection{What the circuit contributes}
The reflections implement a specific quadratic probability rule on the encoded data. The gate sequence and the direct evaluator agree numerically, so a change of execution backend alone cannot improve the ideal prediction. For the soft-target models, the largest recorded TV discrepancy between the original logical circuit probabilities and the analytical probabilities was below $10^{-12}$. Agreement at that precision establishes consistency of the implementations. It says nothing about the accuracy of the benchmark labels.

The matched ridge comparisons put the gains over the earlier fixed-rotation model in perspective. Eight-qubit accuracy rose from 44.70\% to 72.75\% after both the representation and circuit changed. Over the same transition, mean CX count rose from 12.3 to 2,959.1. The updated features also supported a 74.30\% linear classifier. The available evidence cannot assign the gain to the reflection circuit alone.

\subsection{Interpretation of typed outputs}
A customer-service message about duplicate billing, an urgent refund and threatened cancellation illustrates the semantics of the interface. The eight-qubit implementation selected billing and the highest of three urgency categories. It assigned 53.54\% of the sampled probability mass to churn-risk levels two and three on a four-level scale. This quantity describes a thresholded ordinal prediction. Interpreting it as a 53.54\% probability of actual cancellation would require outcome data and independent calibration.

The interface maps requested fields to trained schemas and supplies a default account profile when metadata are absent. It executes each question separately. Instructions describe the requested mapping but cannot train a new output at inference. The example tests the interface only. Comparisons with general decision engines require matching the candidate labels, input information and adaptation budget. For example, the published Banking77 comparison in Laya version 0.4.14 uses 72 labels for Jev and 77 for Laya \cite{laya0414}. Those figures cannot establish a ranking against the task-specific classifiers evaluated here.

\subsection{Limits and further experiments}
The Banking77 controls isolate the effect of padding for this construction. They leave open whether a wider circuit that deliberately mixes amplitudes into the added coordinates would benefit from the same 127 or 255 features. The linear comparisons match the inputs but use different objectives and validation budgets. AG News still lacks comparable full-test classical controls and a fixed-rank width comparison. Repeated fitting on prespecified splits would help quantify sensitivity to training and selection.

A random-label control would test how much of the fitting performance the model can retain after the association between inputs and labels is broken. Such controls have revealed that quantum neural networks can fit random labels \cite{gil24}.

The routing experiment uses nested subgraphs, so both connectivity and width change across the panel. Its comparison with complete connectivity holds width fixed. The nine noise probes cover three question types on two inputs. Future work should vary input states within each schema, compare alternative layouts and test smaller circuits on physical hardware. The projected gate counts for larger registers depend on the dense synthesis used here.

\section{Conclusion}
Seven qubits reduced the average routed CZ count by 50.6\% relative to eight on the selected subgraphs. The recorded two-answer lead at seven qubits reversed under ideal evaluation. On Typed Decisions, ridge regression achieved higher observed accuracy at all three widths. On Banking77, padding the same features more than doubled the dense CX count without changing any ideal decision. Rehashing into 255 buckets at fixed width improved ideal accuracy by 5.52 points, yet logistic regression retained a 15.29-point lead on those features. At ten qubits, rehashing into 1,023 buckets added 4.81 points over the padded model, while the linear classifier retained a 13.47-point lead. The engineering experiments show why simply collecting more samples cannot resolve every error. Additional shots improved recovery of the noiseless mode, but the local noise model drove the outputs of the deepest probes close to the distribution determined by the decoder alone. For these dense circuits, reducing the number of two-qubit gates is a more immediate engineering priority than increasing the register width. The simulations provide no evidence of a quantum advantage.

\appendix

\section{Workflow and configuration results}
\label{app:typed}
Table~\ref{tab:workflow} separates the four workflows. The seven-qubit classifier answered 16 more agent-trace questions correctly than the eight-qubit classifier. The latter gained eight correct answers in customer service and six in security incidents. The two classifiers tied on invoice processing. These differences largely cancel in the aggregate.

\begin{table}[htbp]
\centering
\small
\setlength{\tabcolsep}{5pt}
\caption{Accuracy (\%) by workflow on 500 official decisions per row. The earlier eight-qubit model used fixed rotations. The middle three columns use soft benchmark targets. The specialist is the Laya model.}
\label{tab:workflow}
\begin{tabular}{lrrrrr}
\toprule
Workflow & Earlier 8q & 6q & 7q & 8q & Specialist\\
\midrule
Agent traces &38.80&73.00&77.20&74.00&73.20\\
Customer service &39.40&63.20&65.60&67.20&76.40\\
Invoices &50.40&77.60&80.00&80.00&80.20\\
Security incidents &50.20&69.20&68.60&69.80&76.80\\
\midrule
Overall &44.70&70.75&72.85&72.75&76.65\\
\bottomrule
\end{tabular}
\end{table}

Table~\ref{tab:config} reports the five supervision and width combinations. The development set contains 1,200 decisions per configuration. Each official test run adds 2,000 decisions. Together these runs account for 65,536,000 terminal samples. The resampling analysis uses the stored probabilities and adds no circuit executions.

\begin{table}[htbp]
\centering
\small
\setlength{\tabcolsep}{5pt}
\caption{Development and test accuracy, test agreement with the specialist and test calibration. The first three numeric columns are percentages. ECE uses unscaled sampled probabilities. Ties count as errors.}
\label{tab:config}
\begin{tabular}{lrrrrr}
\toprule
Configuration & Development & Test & Agreement & ECE & Ties\\
\midrule
6q soft &73.33&70.75&79.20&0.2743&3\\
7q soft &73.50&72.85&79.75&0.3063&1\\
8q soft &74.25&72.75&80.00&0.2994&3\\
8q hard &74.00&71.60&80.45&0.2618&1\\
8q teacher pilot &68.75&66.75&77.55&0.2301&3\\
\bottomrule
\end{tabular}
\end{table}

Table~\ref{tab:stages} compares the predictors at each stage using identical case indices. The initial circuits achieved 72.30\%, 72.60\% and 74.15\% accuracy at six, seven and eight qubits, respectively. The intervals condition on the fitted checkpoints and the recorded samples.

\begin{table}[htbp]
\centering
\small
\setlength{\tabcolsep}{5pt}
\caption{Changes in accuracy in percentage points with paired 95\% case bootstrap intervals. Each row gives the first predictor minus the second. Initial and selected refer to ideal modes.}
\label{tab:stages}
\begin{tabular}{clrr}
\toprule
Qubits & Comparison & Change & 95\% interval\\
\midrule
6 & Initial minus ridge & $-0.60$ & $[-1.85,0.70]$\\
  & Selected minus initial & $-1.05$ & $[-1.90,-0.20]$\\
  & Sampled minus selected & $-0.50$ & $[-1.30,0.30]$\\
\midrule
7 & Initial minus ridge & $-0.60$ & $[-1.95,0.75]$\\
  & Selected minus initial & $+0.20$ & $[-0.15,0.55]$\\
  & Sampled minus selected & $+0.05$ & $[-0.65,0.80]$\\
\midrule
8 & Initial minus ridge & $-0.15$ & $[-1.20,0.90]$\\
  & Selected minus initial & $-0.45$ & $[-1.00,0.10]$\\
  & Sampled minus selected & $-0.95$ & $[-1.75,-0.20]$\\
\bottomrule
\end{tabular}
\end{table}

\section{Fitting and model selection}
\label{app:fit}
\subsection{Typed feature construction}
The numerical indicators depend on the workflow. Invoice features compare totals and quantities and flag duplicate identifiers and payment status. Customer-service features describe the account tier, history and message. Security features encode the alert type, asset context and event history. Agent features identify actions and constraint violations. These choices introduce domain knowledge before the circuit receives the input.

The lexical block contains lowercase words of at least three characters and adjacent word pairs. An eight-byte BLAKE2b digest determines each bucket by modular reduction and the sign by its high bit. The numerical and lexical blocks occupy disjoint coordinates of a 248-dimensional vector. After normalization of each nonzero block, the encoder combines them as $f=\cos(\mu)f_1+\sin(\mu)f_2$. For smaller registers, it pads the vector with zeros to a multiple of $D-8$ and sums consecutive blocks of length $D-8$ coordinate by coordinate. An orthonormal type-II discrete cosine transform of the normalized result gives $g$. The input state has coordinates $(b,ag^\top,0_7^\top)^\top$.

\subsection{Initialization and refinement}
Let $F$ stack the rows $g^\top$, let $F_c$ denote the column-centered matrix and let each row of $Y$ contain the corresponding target probabilities minus $1/K$. Bars denote row averages. The multi-output ridge coefficients and intercept are
\begin{equation}
\begin{aligned}
 B &= F_c^\top(F_cF_c^\top+\lambda I)^{-1}(Y-\mathbf{1}\bar Y),\\
 c &= \bar Y-\bar F B .
\end{aligned}
\end{equation}
The linear comparator predicts the largest component of $g^\top B+c$. The circuit initialization uses $B=L\Sigma V^\top$, with $\gamma=\max(\sigma_1,10^{-9})$ for the largest singular value $\sigma_1$. Let $\operatorname{unit}(z)=z/\|z\|_2$. Define
\begin{equation}
\begin{aligned}
 v &= \operatorname{unit}\left(\mathbf{1}/\sqrt K+ac^\top/(\gamma b)\right),\\
 P &= I-vv^\top,\\
 W &= PV\operatorname{diag}\big((\sigma_i/\gamma)^\alpha\big)L^\top,\\
 G &= P-WW^\top.
\end{aligned}
\end{equation}
Since the rescaled singular values lie in $[0,1]$, $G$ is positive semidefinite. Clipping small negative eigenvalues introduced by rounding gives a numerical square root. The $K$ rows of $[\,v\mid W\mid G^{1/2}\mid 0\,]$ have Gram matrix $vv^\top+WW^\top+G=I$. The last zero block has $7-K$ columns for the supported schemas.

Each reflection maps the current row to a signed coordinate vector and preserves the previously aligned directions. The implementation checks both the row Gram matrix and the final alignment to an absolute tolerance of $10^{-9}$. The grid comprises $\mu\in\{0,0.35,0.85\}$, $a\in\{0.35,0.60,0.78\}$, $\lambda\in\{0.01,0.1,1,3\}$ and $\alpha\in\{1,0.55\}$.

Starting from the selected normals $R_0$, the optimizer minimizes mean target cross-entropy plus $\rho\|R-R_0\|_F^2/2$ over normalized reflection vectors. L-BFGS-B uses analytical gradients and up to 45 steps for each $\rho\in\{0.05,0.005\}$ \cite{byrd95}. The selection criterion adds one quarter of the validation cross-entropy to a normal approximation of the probability that the strongest rival beats the target mode in 4,096 shots. Selection considers the initialization, steps 2, 5, 10, 20, 30 and 45 when available, and the last step.

\subsection{Text encoding and selection}
The TF--IDF vocabulary contains up to 60,000 unigrams and bigrams. The vectorizer uses sublinear term frequency and minimum document frequencies of three for AG News and two for Banking77. It removes English stop words on AG News. Truncated SVD uses five iterations and seed 411. After subtracting the fitting mean, the encoder divides each coordinate by its singular value raised to $\beta\in\{0,0.5,1\}$ and normalizes the vector.

The alternative encoder uses signed CRC32 hashing with unit weight for words and weight 0.35 for character trigrams. It drops the leading constant from the normalized augmented vector, subtracts the fitting mean and normalizes again. Both text pipelines search $\lambda\in\{0.1,10,100\}$ and $a\in\{0.35,0.65,0.85,0.96\}$. Ideal validation accuracy determines the checkpoint before temperature fitting. The vocabulary, inverse document frequencies and projection must match the selected SVD checkpoint.

\subsection{Banking77 model selection}
The initial shuffle used seed 411. Logistic regression used the L-BFGS solver and the linear SVM used LinearSVC. Each search combined $C\in\{0.1,1,10\}$ with either uniform weights or inverse-frequency class balancing. Ridge classification used $\alpha\in\{0.1,1,10,100\}$. The first candidate attaining the highest validation accuracy was retained within each family. At 127 and 255 buckets, logistic regression selected $C=10$ with balancing and the SVM selected $C=1$ without balancing. Ridge selected $\alpha=1$ at 127 buckets and $10$ at 255. The circuit used 12 penalty and scale combinations per configuration. The eight-qubit padding control uses the final run verified against the checkpoint digest and the zero coordinates.

\section{Data revisions and verification}
\label{app:data}
The experiments use the following Hugging Face dataset revisions.
\begin{itemize}
\item \footnotesize\texttt{LocalLLaMA/typed-decisions}\\
\texttt{fab1839aa329dab5429c3084a62b3e96ba2b3113}
\item \footnotesize\texttt{fancyzhx/ag\_news}\\
\texttt{eb185aade064a813bc0b7f42de02595523103ca4}
\item \footnotesize\texttt{PolyAI/banking77}\\
\texttt{1846984189f2bc0ac51c6fc3a600fa9e1714e0c6}
\end{itemize}

The Typed Decisions environment specifies Qiskit 2.6.1 and Qiskit Aer 0.18.2. The frozen inputs, original observations and code are available in the repository at commit \texttt{4832752} \cite{qcenn}. The supplementary files include case totals that preserve the pairing across models without reproducing the original messages. The verification script recomputes paired intervals from these totals. A second script checks recorded modes, shot totals and gate counts against the full Typed Decisions archive. Independent numerical checks on random unit vectors test orthogonality, probability identities and the reference cross term at the reported widths. The supplementary files also provide the device parameters, circuit-level observations, timing series, shot summaries and scripts for reconstructing the engineering tables.

\section*{Acknowledgments}
The authors acknowledge the EuroHPC Joint Undertaking for access to Eviden Qaptiva emulation resources at the Leibniz Supercomputing Centre (LRZ), Germany, through the EuroHPC Quantum Access Pilot Call (project EHPC-QCP-2026Q03-050). The authors thank LRZ for supporting preparatory benchmarking. All circuit results reported here are simulations.

\end{document}